\documentclass[conference,10pt,letterpaper]{IEEEtran}
\usepackage[utf8]{inputenc}
\usepackage[russian,USenglish]{babel}

\usepackage{hyperref}
\usepackage{amsmath}
\usepackage{amssymb}
\usepackage{pifont}
\usepackage[nomain,nopostdot,acronym]{glossaries}
\usepackage{graphicx}
\usepackage[caption=false]{subfig}
\usepackage{textcomp}
\usepackage{xcolor}
\IEEEoverridecommandlockouts
\usepackage{graphicx}
\usepackage{lipsum}
\usepackage[final]{pdfpages}
\usepackage[most]{tcolorbox}
\usepackage{xargs}
\usepackage{wrapfig}
\usepackage[export]{adjustbox}
\usepackage{pgfplots}
\pgfplotsset{
    compat=1.18,
    tick label style={font=\tiny},
    label style={font=\tiny},
}
\usepgfplotslibrary{groupplots}
\usepgfplotslibrary{external}

\usepackage[normalem]{ulem}

\usepackage{booktabs}
\usepackage{multirow}
\usepackage{dblfloatfix}

\definecolor{color0}{HTML}{00429D}
\definecolor{color1}{HTML}{844D99}
\definecolor{color2}{HTML}{C3608E}
\definecolor{color3}{HTML}{EF8078}
\definecolor{color4}{HTML}{FFB047}

\definecolor{darkgrey176}{HTML}{b0b0b0}
\usepgfplotslibrary{fillbetween}

\begin{document}
\pagestyle{empty}
\setlength{\abovecaptionskip}{10pt plus 3pt minus 2pt}

\title{Starlink in a Box: A Statistical Evaluation Framework for Testing Congestion Control}

\author{\IEEEauthorblockN{Andreas Casparsen\IEEEauthorrefmark{1}, Rasmus Sibbern Frederiksen\IEEEauthorrefmark{1}, Jonas Ellegaard Jakobsen\IEEEauthorrefmark{1},\\ Federico Chiariotti\IEEEauthorrefmark{2} Jimmy Jessen Nielsen\IEEEauthorrefmark{1} Israel Leyva-Mayorga\IEEEauthorrefmark{1}, Petar Popovski\IEEEauthorrefmark{1}}
\IEEEauthorblockA{\IEEEauthorrefmark{1}Department of Electronic Systems, Aalborg University, Aalborg, Denmark\\
Emails:\{aca,rsfr,jej,jjn,ilm,petarp\}@es.aau.dk
}
\IEEEauthorblockA{\IEEEauthorrefmark{2}Padova university, Padova, italy\\
Email:federico.chiariotti@unipd.it
}

}

\maketitle

\newacronym{tcp}{TCP}{Transmission Control Protocol}
\newacronym{udp}{UDP}{User Datagram Protocol}
\newacronym{quic}{QUIC}{Quick UDP Internet Connections}
\newacronym{cc}{CC}{Congestion Control}
\newacronym{rtt}{RTT}{Round-Trip Time}
\newacronym{owd}{OWD}{One-Way Delay}
\newacronym{ul}{UL}{Uplink}
\newacronym{dl}{DL}{Downlink}
\newacronym{e2e}{E2E}{End-to-End}
\newacronym{bdp}{BDP}{Bandwidth-Delay Product}
\newacronym{mtu}{MTU}{Maximum Transmission Unit}
\newacronym{ack}{ACK}{Acknowledgement}
\newacronym{cwnd}{cwnd}{Congestion Window}

\newacronym{cubic}{CUBIC}{CUBIC}
\newacronym{bbr}{BBR}{Bottleneck Bandwidth and Round-trip propagation time}
\newacronym{reno}{Reno}{Reno}

\newacronym{leo}{LEO}{Low Earth Orbit}
\newacronym{geo}{GEO}{Geostationary Earth Orbit}
\newacronym{ntn}{NTN}{Non-Terrestrial Network}
\newacronym{ho}{HO}{Handover}
\newacronym{pop}{PoP}{Point of Presence}
\newacronym{ut}{UT}{User Terminal}

\newacronym{irtt}{IRTT}{Isochronous Round-Trip Tester}
\newacronym{ntp}{NTP}{Network Time Protocol}
\newacronym{icmp}{ICMP}{Internet Control Message Protocol}

\newacronym{acf}{ACF}{Autocorrelation Function}
\newacronym{cdf}{CDF}{Cumulative Distribution Function}
\newacronym{pdf}{PDF}{Probability Density Function}
\newacronym{gmm}{GMM}{Gaussian Mixture Model}
\newacronym{evt}{EVT}{Extreme Value Theory}
\newacronym{gpd}{GPD}{Generalized Pareto Distribution}
\newacronym{mse}{MSE}{Mean Squared Error}
\newacronym{var}{VAR}{Vector Autoregression}

\newacronym{qos}{QoS}{Quality of Service}
\newacronym{qoe}{QoE}{Quality of Experience}
\newacronym{sla}{SLA}{Service Level Agreement}
\newacronym{5g}{5G}{Fifth Generation}
\newacronym{6g}{6G}{Sixth Generation}
\newacronym{nr}{NR}{New Radio}
\newacronym{ks}{KS}{Kolmogorov–Smirnov test}
\newacronym{ws}{WS}{Wasserstein}

\newacronym{edf}{EDF}{Earliest Deadline First}
\newacronym{aqm}{AQM}{Active Queue Management}
\newacronym{fai}{FAI}{Fixed Assignment Interval}
\newacronym{lsd}{LSD}{Log Spectral Distance}
\newacronym{rms}{RMS}{Root Mean Square}

\newacronym{cca}{CCA}{Congestion Control Algorithm}
\newacronym{std}{SD}{Standard Deviation}
\newacronym{ar}{AR}{Autoregressive}

\newacronym{lnp}{LNP}{Log Normalized Periodogram}

\noindent
\begin{abstract}
Satellite mega-constellations such as Starlink 
enable connectivity on a global scale, providing high-speed service to remote areas. However, the frequent handovers and abrupt changes due to orbital dynamics and handover induce abrupt shifts in capacity and latency, affecting the performance of transport layer solutions. Furthermore, the proprietary nature of the network limits researchers to black-box analysis, and capacity and round-trip time cannot be reliably measured simultaneously. In this work, we adopt a block bootstrapping approach to solve the observer issue, exploiting regularities in the scheduling and link statistics to reconstruct paired period observations. A paired reconstruction allows for a fair and repeatable comparison of \glspl{cca}, which is impossible under unmatched simulations, which are statistically distinct from the real link, and live tests, in which the effects of the algorithm and the realization of the link are impossible to separate. Finally, we validate the framework by testing CUBIC, Reno, and \gls{bbr}, replicating the main results from the literature through trace-based emulation and enabling a deeper study of the causes behind each algorithm's issues.
\end{abstract}

\renewcommand\IEEEkeywordsname{Keywords}
\noindent

\IEEEpeerreviewmaketitle

\section{Introduction}
\label{sec:intro}

Starlink and other \gls{leo} satellite constellations are emerging as a critical complement to terrestrial connectivity, providing coverage in unconnected rural areas~\cite{lopez2023connecting} and as an independent connectivity option elsewhere~\cite{lopez202212}. The closed nature of Starlink's protocols, however, poses significant challenges to optimizing applications running over non-terrestrial connections.  
Terrestrial wireless networks have known properties and limitations, which allow for solutions that accommodate and characterize their features~\cite{khorov2023boosting};
the black-box nature of Starlink and its high performance variability over time make it difficult to fairly evaluate the performance of higher-layer algorithms, hindering system design.

\begin{figure}
    \centering
    \includegraphics{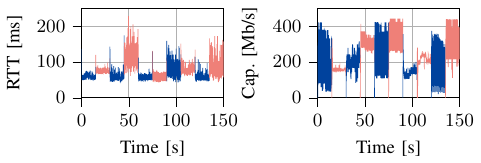}
    \vspace{-1em}
    \caption{
    Inter- and intra-period variability; significant change in link quality between consecutive periods (indicated with alternating color). The periods in the two subfigures do not coincide and are measured in isolation.
    }
    \label{fig:link_example}
    \vspace{-1em}
\end{figure}

Even though they are constrained to this black-box approach, existing empirical studies have found a periodic pattern~\cite{garcia2024fine}, which has been tied to the Starlink global scheduling and beam assignment~\cite{pan2024measuring,casparsen2026statistical}, with the $15$~s period termed the \gls{fai}~\cite{qin2025timing}. Each \gls{fai} boundary exhibits \gls{rtt} spikes and transient capacity reductions, presumed to correspond to re-allocations of satellite and beam assignments across all users. The link characteristics often change across the boundary, as shown in Fig.~\ref{fig:link_example}: both the  \gls{rtt} and capacity observed by the endpoints may shift. Their stability also varies strongly between periods: they are almost constant in some \glspl{fai}, while varying significantly in others~\cite{garcia2023multi}.

These step-wise variations are particularly harmful to transport layer \glspl{cca}. The packet loss rate at the \gls{fai} boundary, which is $30\%$ in our measurements, is interpreted by most \glspl{cca} as heavy congestion and triggers a complete reset of the \gls{cwnd}. Even Google's \gls{bbr}~\cite{cardwell2016bbr}, which is relatively resilient to physical layer losses due to its use of different congestion signals, suffers from the stepwise changes in link properties, which represent one of the most difficult scenarios for a \gls{cca}. 
Empirical studies observe the capacity utilization of the \gls{tcp} to drop by over $40\%$~\cite{garcia2023multi}, degrading further with path length~\cite{ma2023network}.

Over the past few years, there have been a few attempts to design \glspl{cca} adapted to this environment: SaTCP~\cite{cao2023satcp} freezes \gls{cwnd} during the blackout to prevent handover-induced loss from triggering backoff, and StarQUIC~\cite{kamel2024starquic} applies the same freeze principle to the \gls{quic} protocol, while SATPIPE~\cite{zhao2025satpipe} instead drains the queue during the handover and re-estimates the path afterward. However, these are evaluated over channels that preclude a controlled comparison: SATPIPE and StarQUIC's live Starlink experiments~\cite{zhao2025satpipe, kamel2024starquic} expose each algorithm to a distinct channel realization, while SaTCP is evaluated solely in a geometry-driven emulator (LeoEM) that omits the wireless link dynamics of real Starlink deployments. Broader simulation studies evaluate several \glspl{cca} over analytical channel models~\cite{mazilu2025evaluating, barbosa2023comparative}, and trace-driven emulation~\cite{kamel2024starquic} offers repeatability, but neither reproduces the volatility of performance over time nor the correlation between \gls{rtt} and capacity, since these metrics are modeled or injected independently.

The two traditional approaches to evaluating \glspl{cca}, live testing and simulation,  both have significant methodological issues when applied to Starlink. Live-network comparisons run algorithms across separate, non-overlapping periods, measuring capacity through saturating \gls{udp} flows in independent intervals as a baseline~\cite{ohmori2025leo, kamel2024starquic, garcia2025tcp}. Since per-period capacity and \gls{rtt} distributions shift substantially within and among runs~\cite{mohan2024multifaceted}, a difference measured between algorithms cannot be separated from the difference between the periods they happened to encounter. Moreover, the Starlink network is constantly expanding and evolving, so the shifting conditions  prevent long-term comparisons.

Simulation provides a controlled and repeatable environment, but requires either a white-box channel model or a recording of the channel taken independently of the protocol under test, as replaying a single-workload trace introduces systematic evaluation bias when comparing protocols with different traffic patterns~\cite{sentosa2025cellreplay}.
Starlink's proprietary global scheduler~\cite{tanveer2023making} seems to rule out both options. 
Characterizing the link further requires joint knowledge of the capacity $C_k(t)$ and the \gls{rtt} $L_k(t)$ within each \gls{fai}, and measuring the two simultaneously is precluded by the observer effect~\cite{kleinrock1978principles}: saturating the link to estimate capacity induces queuing delays that contaminate \gls{rtt} observations.

\vspace{0.2cm}{
\centering
\noindent\fcolorbox{color0!90}{blue!10}{
\parbox{0.94\columnwidth}{%
        How can \glspl{cca} be compared over a proprietary network with stepwise changes in link statistics so that observed differences are due to the algorithm rather than to the link realization it encountered? A causal interpretation of the per-period results requires running different \glspl{cca} with the same underlying link statistics, which neither existing approach permits.
    }
}}
\vspace{0.1cm}

We answer this question by exploiting a key result in the Starlink measurement literature: both the \gls{rtt} and capacity are stationary throughout each \gls{fai}~\cite{mohan2024multifaceted, casparsen2026statistical}. If each metric is drawn from a stable intra-period distribution, then observing the two over non-overlapping windows within the same \gls{fai} suffices to characterize the period as a whole, and the resulting characterization can drive a simulation that satisfies the criteria above. We thus measure capacity and \gls{rtt} in alternating windows within every period, reconstruct the unobserved part of each, and replay the resulting paired traces with native kernel \gls{cca} implementations. As every algorithm encounters an identical link realization, performance differences are attributable entirely to the \glspl{cca} themselves.

This work has three central contributions.
First, we characterize the Starlink capacity and \gls{rtt} within a period jointly as a semi-stationary process, showing that both metrics have invariant marginal distributions and temporal-dependence structures across the interval, and reconstruct the unobserved part of each via stationary block bootstrap~\cite{politis1994large, politis2004automatic} to yield joint traces for $4381$ periods. Block bootstrapping preserves the distributional and autocorrelation structure of dependent network traces~\cite{dulas2022method}; we apply it to the \gls{fai} structure, obtaining a surrogate reconstruction without concurrent probing or a white-box channel model.
Second, we present a trace-driven emulation environment running native kernel \gls{cca} implementations, in which each period constitutes a matched trial across algorithms and comparison is therefore \emph{paired} in the statistical sense. Pairing admits a direct comparison between \glspl{cca}, rather than considering aggregate distributions.
Third, we compare \gls{bbr}, CUBIC, and Reno over this environment and account for their behavior across the \gls{fai} boundary using boundary-aligned ensemble responses and \gls{cca} internal metrics, identifying not only which algorithm underperforms but which mechanism does so and when. \gls{bbr} reaches a per-period utilization of $0.77$ against $24$ and $19$ for the loss-based algorithms, and is the only one that attains steady state within a period. On the same underlying measurements, the paired comparison places CUBIC ahead of Reno in 70\% of periods, whereas the unpaired comparison, conventional in live-network evaluation, cannot separate them at all.

The remainder of this paper is organized as follows. Sec.~\ref{sec:framework} introduces the measurement framework and the statistical conditions it rests on, while Sec.~\ref{sec:reconstruction} validates these conditions and presents the reconstruction. Sec.~\ref{sec:emulation} describes the emulation environment. Sec.~\ref{sec:results} presents the evaluation results, and Sec.~\ref{sec:conclusion} concludes the paper.

\section{Measurement Framework}
\label{sec:framework}

The measurement testbed includes a Raspberry Pi~5 client at Aalborg university, a co-located server, and a Starlink terminal \cite{casparsen2026statistical}. Time synchronization is maintained via the Chrony implementation of \gls{ntp} and \gls{rtt} is measured with the \gls{irtt} utility at 2~ms resolution, while link capacity is estimated via \gls{udp} \texttt{iperf3} traffic with per-millisecond byte counts captured by \texttt{tcpdump}.\footnote{The code for the framework is available at \url{https://github.com/andreascas/StarlinkInABox}} All experiments were conducted between 11~PM and 7~AM to minimize interference from neighboring terminals and terrestrial congestion.

\begin{figure}[t]
    \centering
    \includegraphics[width=0.98\columnwidth]{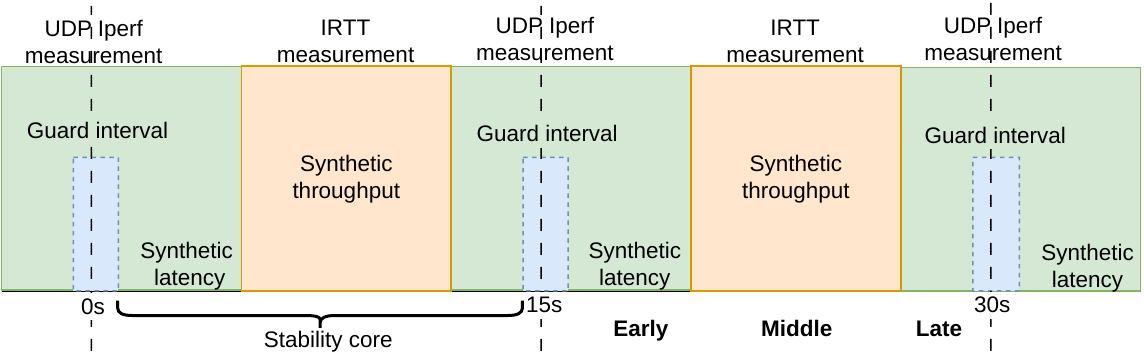}
   \caption{Measurement protocol structure. Apart from the blue segment at \gls{fai}, the remainder is considered stationary.
   }
    \label{fig:system}
    \vspace{-1em}
\end{figure}

Previous studies~\cite{casparsen2026statistical} showed that the deterministic boundary transient is confined to the first $\delta^-=140$~ms and last $\delta^+=75$~ms of each \gls{fai}, with stable a phase reference across several months. Recent performance measurement studies also observe a qualitative behavior for the minimum \gls{rtt}: it remains comparatively stable within an \gls{fai}, but shifts between intervals. Our measurement design exploits this intra-period stability: if both \gls{rtt} and capacity are stable over a period, they need not be observed simultaneously to be paired.

We adopt these observations as motivation to consider the link as a piecewise quasi-static process on non-overlapping periods of duration $T=15$~s, indexed by $k\in\mathbb{N}^+$, with $\mathcal{P}_k=[t_k,t_{k+1})$. The $k$-th period is characterized by two processes: the link capacity $\{C_k(t)\}_{t\in\mathcal{P}_k}$, defined as the service rate granted to the terminal under saturated load, and the end-to-end \gls{rtt} $\{L_k(t)\}_{t\in\mathcal{P}_k}$, defined as the \gls{rtt} experienced by a packet transmitted at time $t$ by a flow offering negligible load. $L_k$ therefore includes any queuing the network is already subject to from cross-traffic, beam scheduling, or internal buffering, but excludes queuing delays induced by the measuring flow itself. We then separate a \emph{guard region} $\mathcal{G}_k$ from the \emph{stationary core} $\mathcal{S}_k=\mathcal{P}_k\setminus\mathcal{G}_k$:
\begin{equation}\label{eq:split}
    \mathcal{P}_k=\mathcal{G}_k\cup\mathcal{S}_k,\quad
    \mathcal{G}_k=[t_k,t_k+\delta^-)\cup(t_{k+1}-\delta^+,t_{k+1}).
\end{equation}
Quasi-stationarity is asserted only in the core:
\begin{equation}\label{eq:quasistationary}
    C_k(t)\overset{d}{\approx}C_k(t')\ \text{ and }\
    L_k(t)\overset{d}{\approx}L_k(t'),\quad
    \forall t,t'\in\mathcal{S}_k .
\end{equation}

To achieve the per-period pairing of capacity and \gls{rtt}, we thus adopt the alternating measurement protocol illustrated in Fig.~\ref{fig:system}. 
Each period is decomposed into three \emph{measurement windows}, grouped into two disjoint \emph{measurement sets} $\mathcal{W}_k^{\mathrm{C}}$ and $\mathcal{W}_k^{\mathrm{L}}$ for
capacity and \gls{rtt}, respectively, such that $\mathcal{W}_k^{\mathrm{C}} \cup \mathcal{W}_k^{\mathrm{L}}\subseteq\mathcal{P}_k$ and  $\mathcal{W}_k^{\mathrm{C}} \cap \mathcal{W}_k^{\mathrm{L}} = \varnothing$. 
The two sets sit differently with respect to the split in \eqref{eq:split}: $\mathcal{W}_k^{\mathrm{L}}\subset\mathcal{S}_k$, whereas $\mathcal{W}_k^{\mathrm{C}}$ comprises two non-contiguous windows bracketing the period boundary, so that $\mathcal{G}_k\subset\mathcal{W}_k^{\mathrm{C}}$. Specifically, we partition each $15$~s \gls{fai} into three windows: capacity is sampled during the intervals $[0, 5)$~s and $[12, 15)$~s, while \gls{rtt} is sampled during the interval $[5, 12)$~s. The \gls{fai} transient is thus \emph{observed} in the capacity metric rather than inferred, allowing us to capture the characteristic ramp-down and ramp-up phases, while the treatment of \gls{rtt} during the \gls{fai} boundary itself, the guard interval in the figure, is addressed in Sec.~\ref{sec:reconstruction}. %
In period $k$, the available observations are
\begin{equation}\label{eq:disjoint}
    \{C_k(t)\}_{t \in \mathcal{W}_k^{\mathrm{C}}},
    \qquad
    \{L_k(t)\}_{t \in \mathcal{W}_k^{\mathrm{L}}},
\end{equation}
and full-period characterization requires the reconstruction of the unobserved part of each metric.

Reconstruction from a half-period observation is statistically valid only if the quasi-static model in \eqref{eq:quasistationary} holds in two specific, testable senses within each period:
\begin{itemize}
    \item[\textbf{R1}] \emph{Marginal invariance}: the marginal distribution of each metric is approximately identical across $\mathcal{W}_k^{\mathrm{C}}$ and $\mathcal{W}_k^{\mathrm{L}}$, so that the observed window is distributionally representative of the unobserved one.
    \item[\textbf{R2}] \emph{Temporal-dependence invariance}: the autocorrelation structure of each metric is approximately identical across the two windows, so that a resampling scheme calibrated on the observed window preserves the temporal dependence of the unobserved one.
\end{itemize}
R1 and R2 together constitute the operational definition of intra-period \emph{semi-stationarity} used throughout this paper. They are assumptions about the Starlink channel, not properties of our method, which we will validate in the following. R2 additionally determines the key design parameter of the reconstruction, the bootstrap block length, which must span the dominant correlation cycle identified in Sec.~\ref{sec:temporal}.

In practice, $C_k(t)$ is estimated by the \gls{udp} goodput observed at the receiver under saturated load, a standard proxy for the bottleneck link rate, and $L_k(t)$ by the \gls{rtt} reported by \gls{irtt}.
Since Starlink uses \texttt{fq\_codel}~\cite{spacex2024latency}, \gls{udp} and tcp-based traffic are treated equally, and we can assume that \gls{udp} serves as an upper bound on capacity.
Throughout the paper, \emph{capacity} refers to estimates of $C_k$, while \emph{\gls{rtt}} refers to estimates of $L_k$.
The capacity observed in $\mathcal{W}_k^{\mathrm{C}}$ constitutes the operational definition of link capacity $C_k$ for period $k$. In the emulation environment, this capacity trace is replayed as the available link rate, and \gls{tcp} utilization is evaluated as the ratio of achieved throughput to the reconstructed $C_k$. While it is a channel capacity at the transport layer,
$C_k$ does not represent the physical capacity of Starlink link, which depends on beam scheduling, cell load, and resource allocation not visible to the end user.
Rather, it saturates the service rate granted to a user terminal: by driving \gls{udp} above the link service rate, the queue is persistently backlogged, so the delivered rate is determined by the network's scheduling decisions.

\section{Statistical Validation and Reconstruction}
\label{sec:reconstruction}

In this section, we validate the marginal and temporal-dependence invariance reconstruction requirements R1 and R2 through statistical analysis over two 8-hour datasets.

\begin{figure}[t]
    \centering
    \includegraphics{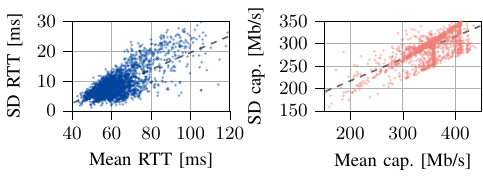}
    \vspace{-1em}
    \caption{Scatter plots of the means and \glspl{std} for the \gls{rtt} and capacity.}
    \label{fig:rtt_meanstd}
    \vspace{-1em}
\end{figure}

We first measure capacity and \gls{rtt} to understand the intra- and inter-period behavior. Fig..~\ref{fig:rtt_meanstd} shows scatter plots of the mean and \gls{std} over each period for both \gls{rtt} and capacity. Both metrics have a strong correlation, with a Spearman coefficient $\rho=0.61$ for the \gls{rtt} and $\rho=0.65$ for capacity. However, the \gls{rtt} often has a very low \gls{std}, while the capacity may vary significantly within a single \gls{fai}, with an \gls{std} close to its mean. 

\begin{figure}[t]
    \centering
    \includegraphics{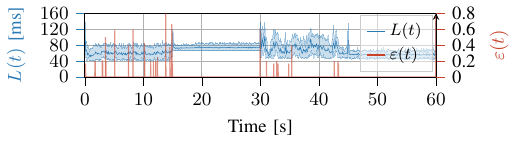}
    \vspace{-1em}
    \caption{\gls{rtt} and packet loss over consecutive \glspl{fai}.}
    \label{fig:lostprobperiods}
    \vspace{-1em}
\end{figure}

\begin{figure}[t]
    \centering
    \includegraphics{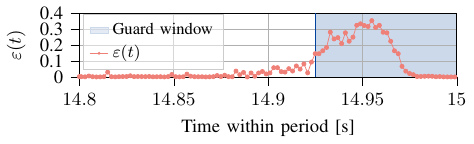}
    \vspace{-1em}
    \caption{Packet loss during the guard interval.}
    \label{fig:lostprob}
    \vspace{-1em}
\end{figure}

Packet loss represents another significant issue, as the most common \glspl{cca} use it as a congestion signal: under a high loss caused by the lower layers, their performance degrades significantly, as they keep trying to back off to reduce it. This loss sensitivity is a well-known phenomenon in wireless networks, and should be mitigated by the underlying technology. Fig.~\ref{fig:lostprobperiods} shows the loss probability $\varepsilon(t)$ for the \gls{irtt} probes, computed over $10$~ms windows (i.e., over $5$ probe samples) through four consecutive \glspl{fai}. We note that periods with a higher variation seem to experience more packet losses, which are often bursty. However, even in intervals with a stable \gls{rtt}, the last part of the \gls{fai} is almost always associated with spikes in the loss probability. We analyze this phenomenon by considering the average loss probability over our dataset, synchronizing it with the \glspl{fai}. Fig.~\ref{fig:lostprob} shows the loss probability at the end of the interval: in correspondence with the first half of the guard interval, loss probability rises to $\sim$33\%. On the other hand, bursty losses are relatively rare, and the average loss probability outside the guard interval is close to $0$.

\begin{figure}[t]
    \centering
    \subfloat[RTT $L(t)$. \label{fig:latency90}]{\includegraphics{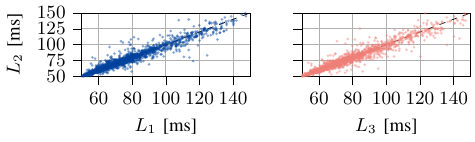}}\\
    \vspace{-1em}
    \subfloat[Capacity $C(t)$. \label{fig:throughput90}]{\includegraphics{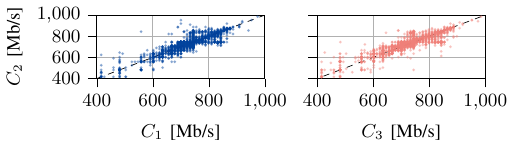}}
    \caption{Matched scatter plots of the 90th percentile of both metrics across intra-period windows.}
    \label{fig:qq_plots}
    \vspace{-1em}
\end{figure}

We also observe that \gls{rtt} and capacity within the same periods are negatively
correlated: across three campaigns, 4614 combined periods, the Spearman coefficient
between mean capacity and mean unloaded \gls{rtt} is $\rho = -0.49$ (varying between $-0.44$ and $-0.53$ in different measurement campaigns), and $\rho = +0.40$ (between $+0.18$ and $+0.57$) between their \glspl{std}. Neither is strong enough for one metric to be inferred
from the other, but a replication that draws \gls{rtt} and capacity independently cannot reproduce the link statistics. The variation between datasets also hints strongly at distributional shifts over time.

\subsection{Intra-Period Stationarity}
\label{sec:intra}

In order to evaluate the stationarity of the capacity and \gls{rtt} distributions, we split the computation in three parts, and compute separate empirical distributions for the early (between $0$ and $5$~s in each \gls{fai}), middle ($5$ to $12$~s), and late ($12$ to $15$~s) periods of each across 1917 period pairs. The \gls{rtt} for three periods are $L_1$, $L_2$, and $L_3$, respectively. An equivalent notation is adopted for capacity. Fig.~\ref{fig:latency90} shows a matched scatter plot plot comparing \gls{rtt} distributions across periods: the distribution of $L_2$ is very close to the distribution for $L_1$ and $L_3$, as the samples cluster close to the diagonal. Fig.~\ref{fig:throughput90} shows a similar result for capacity.

\begin{figure*}
\centering
    \subfloat[RTT \gls{acf}. \label{fig:acf_latency}]{\includegraphics{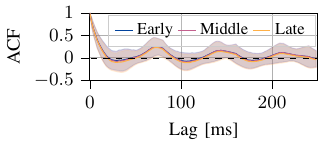}}
    \subfloat[Capacity \gls{acf} (short-term). \label{fig:acf_capacity}]{\includegraphics{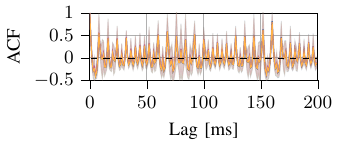}}
    \subfloat[Capacity \gls{acf} (long-term). \label{fig:acf_capacity_long}]{\includegraphics{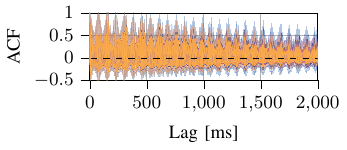}}
    \caption{ACFs of \gls{rtt} and capacity of early, middle, and late windows.}\vspace{-1.5em}
    \label{fig:asd}
\end{figure*}

We also provide quantitative estimates by testing whether the early and late parts of each period are drawn from the same distribution (R1). For period $k$, let $F_k^{\mathrm{early}}$ and $F_k^{\mathrm{late}}$ denote the empirical \glspl{cdf} of a metric in the early and late parts, respectively. We compute the \gls{ks} statistic~\cite{kolmogorov1933sulla}
\begin{equation}\label{eq:ks}
    D_k = \sup_x \bigl|F_k^{\mathrm{late}}(x) - F_k^{\mathrm{early}}(x)\bigr|,
\end{equation}
which measures the largest pointwise \gls{cdf} divergence, and the \gls{ws} distance~\cite{vaserstein1969markov}
\begin{equation}\label{eq:wasser}
    W_k = \int_{-\infty}^{\infty} \bigl|F_k^{\mathrm{late}}(x) - F_k^{\mathrm{early}}(x)\bigr|\,dx,
\end{equation}
which measures the total probability mass that must be transported to align the two distributions. Table~\ref{tab:ks} reports the distribution of $D_k$ and $W_k$ across all periods.

\begin{table}[b]
\vspace{-1em}
    \centering
    \caption{Distribution of per-period $D_k$ and $W_k$ between early and late intra-period windows across 1917 periods.}
    \label{tab:ks}
    \begin{tabular}{llcccc}
        \toprule
        & & \multicolumn{4}{c}{Percentile} \\
        \cmidrule(l){3-6}
        Statistic & Metric & 50th & 75th & 90th & 99th \\
        \midrule
        \multirow{2}{*}{$D_k$ (KS)}
            & Capacity  & 0.080 & 0.110 & 0.149 & 0.237 \\
            & RTT & 0.082 & 0.128 & 0.190 & 0.411 \\
        \midrule
        $W_k$ (WS) [Mb/s] & Capacity  & 20.8 & 29.9 & 39.9 & 66.0 \\
        $W_k$ (WS) [ms]     & RTT &  1.38 &  2.62 &  4.67 & 13.8 \\
        \bottomrule
    \end{tabular}
\end{table}

Both metrics are approximately stationary within periods: the median value reported in Table~\ref{tab:ks} for $D_k$ is below $0.09$ for both capacity and \gls{rtt}, and the median $W_k$ corresponds to approximately $6\%$ of the mean capacity and $2\%$ of the mean \gls{rtt}. Even at the $90$th percentile across periods, $W_k$ remains below $12\%$ for capacity and $8\%$ for \gls{rtt}. Both are an order of magnitude smaller than the capacity disruption caused at the \gls{fai} boundary, consistent with R1: the observed windows are statistically representative of the full period, and the reconstruction bias is negligible for \gls{cca} evaluation.
    
\subsection{Temporal Dependence Stationarity}\label{sec:temporal}

To evaluate the stationarity of the temporal correlation (R2), we consider the \gls{acf} of the \gls{rtt} and capacity over the three sub-periods we defined above, using the full independent dataset for \gls{rtt} and capacity. The \gls{rtt} \gls{acf}, shown in Fig.~\ref{fig:acf_latency}, decays toward zero beyond a $200$~ms lag, but is strikingly consistent across the three intra-period windows. The capacity \gls{acf}, shown in Fig.~\ref{fig:acf_capacity}, decays much more slowly. Instead, it continues to oscillate, with peaks above $0.5$ even seconds later, reflecting the link's underlying scheduling pattern rather than independent samples from a white noise process. Crucially, all three windows are nearly indistinguishable in both figures, consistent with R2: the temporal correlation structure is stable across the period. Long-term correlation remains strong and oscillating, though correlation between periods is weaker for very long lags, as shown in Fig. \ref{fig:acf_capacity_long}.
The \gls{acf} peaks for capacity occur every $160$~ms, indicating a dominant periodic structure that likely reflects the link scheduler's low-level allocation pattern. 
For the \gls{rtt}, the first dominant peak beyond lag zero occurs at $74$~ms (ACF~$= 0.251$), with less pronounced later peaks at $144$ and $212$~ms.

In block bootstrap, the block length must span at least one full correlation cycle: blocks shorter than the dominant cycle would be split across cycle boundaries when resampled, destroying the periodic structure. We therefore set the block size to $160$~ms for capacity and $74$~ms for the \gls{rtt}, aligning each block with a full correlation cycle and ensuring the resampled sequences preserve the original temporal dependence.

\begin{table}[b]
    \centering
    \caption{Synthesis quality for RTT versus block length in the early window (mean RTT 67.5~ms).}
    \label{tab:lat_block_sweep}
    \setlength{\tabcolsep}{4pt}
    \begin{tabular}{lcccccc}
        \toprule
        & \multicolumn{6}{c}{Block length [ms]} \\
        \cmidrule(l){2-7}
        Statistic & 20 & 40 & 74 & 144 & 200 & 400 \\
        \midrule
        KS [\%]            & 7.08 & 7.04 & 7.00 & 6.83 & 6.87 & 6.95 \\
        WS [\%]            & 1.88 & 1.92 & 1.88 & 1.86 & 1.87 & 1.90 \\
        $d_{\mathrm{LNP}}$ & 0.7440 & 0.5884 & 0.5309 & 0.4707 & 0.4537 & 0.4355 \\
        \bottomrule
    \end{tabular}
\end{table}

\begin{table}[b]
    \centering
    \caption{Synthesis quality for capacity versus block length in the early window (mean capacity 309.9~Mb/s).}
    \label{tab:tp_block_sweep}
    \begin{tabular}{lccccc}
        \toprule
        & \multicolumn{5}{c}{Block length [ms]} \\
        \cmidrule(l){2-6}
        Statistic & 40 & 80 & 160 & 320 & 640 \\
        \midrule
        KS [\%]            & 7.91 & 7.82 & 7.91 & 7.93 & 7.84 \\
        WS [\%]            & 5.21 & 5.16 & 5.20 & 5.22 & 5.21 \\
        $d_{\mathrm{LNP}}$ & 1.6650 & 1.4015 & 1.0228 & 0.7617 & 0.6503 \\
        \bottomrule
    \end{tabular}
\end{table}

\subsection{Block Bootstrap Reconstruction}\label{sec:synthesis}

Having established intra-period semi-stationarity, we validate that block bootstrap reproduces the statistical structure of the unobserved part. For each period, a bootstrapped complement $\hat{\mathbf{x}}$ is generated from the observed part and compared against the independently measured second half as ground truth. By construction, block bootstrap reproduces the marginal distribution of the seed regardless of block length, while autocorrelation at lag $\tau$ is retained in proportion to $\max(0, 1-\tau/M)$ for a block of length $M$: near-perfect for $\tau \ll M$, tapering linearly to zero as $\tau \to M$. Choosing $M$ is therefore a trade-off between preserving temporal structure at longer lags and retaining enough unique blocks in the seed to avoid degenerate repetition; we quantify this trade-off directly in Table~\ref{tab:lat_block_sweep}  and Table~\ref{tab:tp_block_sweep}.
Following the practice of validating synthetic network traces by their preservation of temporal correlation structure~\cite{lin2020doppelganger}, we require a comparative metric. We quantify the discrepancy between the bootstrapped complement $\hat{\mathbf{x}}$ and the independently measured second half $\mathbf{x}$ by a frequency-domain distance, the \gls{lnp} distance~\cite{caiado2006periodogram}, a standard tool for comparing time series by their dependence structure. The normalized periodogram is
\begin{equation}
    \bar{P}(w_j) = P(w_j)\left(\hat{\gamma}_0\right)^{-1},
    \label{eq:np}
\end{equation}
where $P(w_j)$ is Welch's averaged periodogram~\cite{welch1967use} at frequencies $w_j$,
$j = 1, \dots, J$, and $\hat{\gamma}_0$ is the sample variance of the series, so that $\bar{P}$ captures spectral shape independently of overall power. The distance is then
\begin{equation}
    d_{\mathrm{LNP}} = \Biggl( \frac{1}{J} \sum_{j=1}^{J}
    \bigl[ \log (\bar{P}_{\hat{x}}(w_j)) - \log (\bar{P}_{x}(w_j))
    \bigr]^2 \Biggr)^{1/2}.
    \label{eq:lnp}
\end{equation}
The raw periodogram is not consistent: its per-frequency variance does not decay as the record lengthens, and this scatter inflates the distance $d_{\mathrm{LNP}}$ independently of true spectral agreement. Welch averaging suppresses this variance, so that $d_{\mathrm{LNP}}$ reflects genuine differences in the temporal structure of the series, rather than estimation noise.

\paragraph{Measurement windows and guard intervals}
As above, each $15$~s period is divided into three windows, consistent with the early, middle and late periods above, measured from the moment the link recovers after the \gls{fai}. A guard interval of 140~ms is applied at the period start, excluding the non-stationary transition region immediately following link recovery, while a 75~ms guard interval is applied at the period end, corresponding to the onset of pre-handover capacity degradation. Bootstrap seeds are drawn from the guard-free interior of each window only. Capacity is measured by \texttt{iperf3} during the early and late windows. \gls{irtt} probes run continuously throughout the full period, but \texttt{iperf3}-induced downlink saturation causes approximately $42\%$ probe loss during the early and late phases, making the middle window the only source of reliable \gls{rtt} measurements. Unloaded \gls{rtt} is defined operationally: any middle-window bin where measured capacity exceeds $5$~Mb/s is excluded from the seed, handling session-boundary overlap between the \texttt{iperf3} and \gls{irtt} windows without requiring additional timing assumptions.
Periods where fewer than 2~s of valid unloaded \gls{rtt} remain after this filter are discarded. A $700$~ms startup exclusion is applied at the head of the late window, where buffers must refill after the $7$~s \texttt{iperf3}-idle middle interval. This is heuristically chosen given the time it took for capacity to catch up and match the rest of the late window. Specifically, these $700$~ms are synthesized from the late window. 

\paragraph{Block length selection}
Table~\ref{tab:lat_block_sweep} and Table~\ref{tab:tp_block_sweep} report \gls{ks}, \gls{ws}, and LNP over block length for \gls{rtt} and capacity, respectively.\footnote{KS and WS are expressed as a percentage of the mean reference value; $d_{\mathrm{LNP}}$ is the Welch-smoothed spectral distance.} Consistent with the marginal-invariance property above, \gls{ks} and \gls{ws} are essentially flat across the tested range. Conversely, LNP decreases monotonically with block length, consistent with the tapering argument above. We select  74~ms for \gls{rtt} and 160~ms for capacity, matching the dominant \gls{acf} peaks identified in Sec.~\ref{sec:temporal}. Longer blocks yield lower $d_{\mathrm{LNP}}$, but at the cost of fewer unique blocks in the seed. We therefore take the smallest block that spans one full correlation cycle, accepting the higher spectral distance in exchange for reconstruction diversity.

Finally, we performed an ablation study, isolating the role of the two properties R1 and R2 with a marginal-only baseline and an \gls{ar} filter. Fitting uniform, Laplace, and \gls{gmm} (with up to $5$ components) distributions to the observed part allows us to preserve the marginal distribution while ignoring the structure. The \gls{gmm} model with 5 components was the best one, and it had a comparable \gls{ws} distance for both \gls{rtt} and capacity: it achieved distances of $2.8\%$ and $4.7\%$, respectively, while block bootstrap obtained $2.8\%$ and $4.2\%$. However, the \gls{ks} distance for block bootstrap is significantly lower ($8.6\%$ versus $16.6\%$), showing that ignoring temporal dependence is detrimental in this case. On the other hand, the \gls{ar} approach, even setting a long memory ($480$~ms), performed extremely poorly for the \gls{rtt} and much worse than block bootstrap for capacity.

\begin{figure}[t]
    \centering
    \subfloat[\gls{ks} CDF. \label{fig:bootstrap_ks}]{\includegraphics{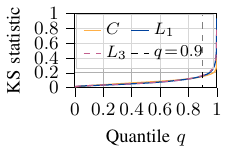}}
    \subfloat[\gls{ws} CDF. \label{fig:bootstrap_ws}]{\includegraphics{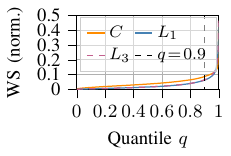}}
    \caption{Distribution distance CDFs for capacity and RTT.}
    \vspace{-1em}
    \label{fig:bootstrap_cdfs}
\end{figure}

\subsection{Period Boundaries}
The \gls{ks} statistic, shown in Fig.~\ref{fig:bootstrap_ks}, remains small for both metrics, confirming the similarity of the distribution. The \gls{ws} distance shown in Fig.~\ref{fig:bootstrap_ws} is very small, exceeding $10\%$ of the average in less than $10\%$ of cases. These confirm that the bootstrapped complement faithfully reproduces the distributional structure of the unobserved part. We can therefore treat the reconstruction as a statistically valid surrogate, which enables \gls{cca} comparison. During the \gls{fai} boundary, which is not covered by the block bootstrap reconstruction, the link is down, and capacity is zero by definition. For \gls{rtt}, blackout bins carry no explicit queueing term: latency is held at $\tau_\text{base}$, a bootstrap sample from the middle-window seed, since capacity vanishes during the outage but propagation delay does not. The queueing delay is emergent: the link stalls while the rate is zero, so a probe sent at time $t$ during the outage is held until link recovery at $t_\text{up}$ and observes
a linearly decreasing delay $\hat{\tau}(t) = \tau_\text{base} + (t_\text{up} - t)$ as $t$ approaches $t_\text{up}$, consistent with the assumption that queued packets are flushed in the first post-blackout scheduling slot. Prescribing this ramp would double-count it against the delay caused by the outage.
We also introduce a constant loss probability, estimated over the full period, to emulate the loss process outside the guard interval.

\section{Emulation Environment}
\label{sec:emulation}
After establishing the statistical validity of the reconstructed traces, we develop an emulator in which \glspl{cca} can be compared fairly. We employ the TheaterQ framework~\cite{ottens2025theaterq}, feeding it the synthetic link traces generated as in Sec.~\ref{sec:synthesis}. TheaterQ emulates a network link in the manner of Netem, but actuates a change in a link parameter substantially more accurately, down to $1$~ms, and respects a configured \gls{rtt} to microsecond-level accuracy~\cite{ottens2025theaterq}. Running the \glspl{cca} on virtual interfaces ensures the use of kernel \gls{cca} implementations, unlike pure simulations, which may rely on a non-native \gls{tcp} stack.

\begin{figure}[t]
    \centering
    \includegraphics{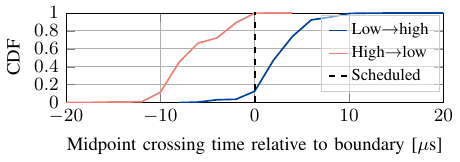}
    \vspace{-1em}
    \caption{Actuation delay \gls{cdf} for rate transitions.}
    \label{fig:actuation}
    \vspace{-1em}
\end{figure}

\subsection{Calibration}
Faithful replay of a reconstructed trace requires the emulator to apply each scheduled change at the intended time and to then deliver the rate that change specifies. We quantify both properties: the \emph{actuation delay}, the time between a scheduled rate change and its effect on observed traffic, and the \emph{rate bias}, the gap between the configured and the achieved rate.

We measure the actuation delay using a synthetic square wave trace alternating between $100$~Mb/s and $200$~Mb/s with a phase duration of $1$~ms for $60$~s. A \gls{udp} sender offering a saturating $800$~Mb/s keeps the emulator's \texttt{qdisc} permanently occupied, so departures are paced solely by the configured rate.
The \texttt{qdisc} queue limit is set to 1000 packets, so the buffer can immediately absorb an increase in the system rate rather than being paced by the end-point interarrival process; when more capacity becomes available, it is filled out at once.
Arrivals are captured via \texttt{tcpdump} at kernel-timestamp precision, and the crossing of the midpoint rate marks the actuation time. Fig.~\ref{fig:actuation} shows the resulting \gls{cdf}. For $99\%$ of transitions in each direction, crossings fall within $12$~\textmu s of the scheduled boundary, with tails reaching $-30$~\textmu s and $+80$~\textmu s. At the $10$~ms update rate used for the Starlink link model, this bounds the actuation error below $0.15\%$ of a phase and the extreme tail below $1\%$, well within \gls{tcp}'s reaction timescale.

\begin{figure}[t]
    \centering
    \includegraphics{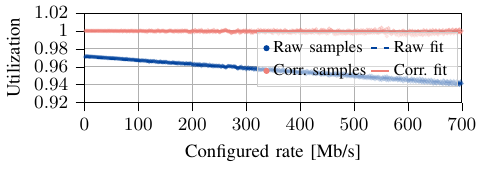}
    \vspace{-1.5em}
    \caption{Emulator utilization versus configured rate, before and after applying the correction of~\eqref{eq:rate_correction}.}
    \label{fig:utilization_test}
    \vspace{-1em}
\end{figure}

The rate bias is characterized by sweeping the \gls{udp} rate from $1$ to $700$~Mb/s in $1$~Mb/s steps, holding each rate for $30$~s. As Fig.~\ref{fig:utilization_test} shows, achieved utilization falls linearly as the configured rate grows. This is caused by the constant offset from Ethernet and IP/\gls{udp} header overhead ($2.98\%$ for a $1368$~B \gls{udp} payload), which makes the emulator account for more bytes per packet than the recorded application-level payload reflects, and by a residual scheduling drift that scales with the configured rate. The utilization is thus modeled as $u(r) = \alpha - \beta r$, where $r$ is the configured rate in Mb/s, $\alpha$ the header-overhead offset, and $\beta$ the rate-dependent drift. The sweep yields $\alpha = 0.9707$ and $\beta = 4.11 \times 10^{-5}$, giving the corrected rate
\begin{equation}\label{eq:rate_correction}
r_c(r) = \left(0.9707 - 4.11 \times 10^{-5} r\right)^{-1}r.
\end{equation}
Applying $r_c$ reduces the residual error to at most $0.6$ percentage points (at $561$~Mb/s) within the range of link rates observed on Starlink.

\subsection{Queue Modeling}

The emulator models the downlink direction exclusively, with uplink capacity left uncontested. This is justified by our measurement setup in which the \gls{ack} stream imposes a negligible uplink load.  Starlink's internal queuing system is not observable, so we model it as a DropTail queue~\cite{gettys2012bufferbloat} whose size we estimate from our own measurements.
The estimate uses a mixed dataset, following the measurement protocol of Fig.~\ref{fig:system} except that \gls{irtt} probing spans the whole period, including the early and late windows in which the saturating \gls{udp} sender is active. Each period therefore yields both a loaded \gls{rtt} and an unloaded \gls{rtt}. Samples adjacent to a \gls{fai} are excluded via the guard interval defined in Sec.~\ref{sec:synthesis}, so that transient switching artifacts do not contaminate the estimate. For each remaining period~$k$, the queuing delay is estimated as $   \delta_k = \widetilde{\mathrm{RTT}}_{\mathrm{loaded},k} - \widetilde{\mathrm{RTT}}_{\mathrm{unloaded},k}$,
where $\widetilde{\cdot}$ denotes the within-window median, and $\mathrm{RTT}_{\mathrm{loaded},k}$ and $\mathrm{RTT}_{\mathrm{unloaded},k}$ are the \glspl{rtt} probed while the \gls{udp} sender is active and idle, respectively. Taking the median per window removes the influence of within-period jitter, which varies substantially across periods. Under saturating \gls{udp} load, the bottleneck buffer remains consistently full, so the loaded \gls{rtt} exceeds the unloaded \gls{rtt} by the full drain time of that buffer, provided the network's own queuing is unchanged between loaded and unloaded windows. The per-period occupancy thus follows as $B_k = \delta_k \bar{C}_k$, where $\bar{C}_k$ is the mean throughput during the loaded window of period~$k$. The emulator queue size is then set to $\hat{B} = Q_{99}(\{B_k\})$, the 99th percentile across periods and hence a depth exceeded in only $1\%$ of them.

Across periods, $Q_{99}(\{\delta_k\}) \approx 8.4$~ms and the median $\bar{C}_k$ is $331.3$~Mb/s, giving $\hat{B} \approx 254$ \gls{mtu}-sized packets ($\approx 359$~kB including protocol overhead). A loaded--unloaded gap ($\delta_k$) of only a few milliseconds is small for a link driven to saturation, where an unmanaged buffer would inflate the \gls{rtt} by far more~\cite{gettys2012bufferbloat}. It is therefore consistent with SpaceX's mid-2024 deployment of \texttt{fq\_codel}-based \gls{aqm}~\cite{spacex2024latency, kassem2022starlink}: DropTail at this depth bounds the queuing delay, keeping the emulation within the observed operational range.

\subsection{Trace Replay}
The two calibration results enter the replay as follows. For each bin of the reconstructed trace, the emulator uses the corrected rate $r_c(C_k(t))$ of~\eqref{eq:rate_correction} rather than with $C_k(t)$ itself, so that the delivered rate tracks the reconstructed capacity to within the residual reported above. The reconstructed \gls{rtt} $L_k(t)$ is replayed as the base delay, with the DropTail buffer of depth $\hat{B}$ at the bottleneck. Since $L_k$ is probed in $\mathcal{W}_k^{\mathrm{L}}$ with the \gls{udp} sender idle, it carries no load-induced queuing, so queuing delay under \gls{tcp} load is produced by the emulator's buffer alone and is not double counted.

\section{CCA Evaluation}
\label{sec:results}
With the emulator of Sec.~\ref{sec:emulation} calibrated, we use it both to check that the reconstructed traces reproduce \gls{cca} behavior observed live over Starlink, and to demonstrate the per-period inference that pairing admits but an unpaired live comparison cannot.
We evaluate \gls{bbr}, CUBIC, and Reno over three separate measurement campaigns, totaling $20$~hours, which were then replayed through TheaterQ, using a single \gls{tcp} flow per run.
Every algorithm replays the identical trace, so period index $p$ denotes the same channel realization throughout and results are paired by construction, with no alignment procedure required.
A small number of periods in one dataset exhibit an average capacity in the kb/s range, which we attribute to transient service outages rather than to normal scheduling variation. Since a \gls{cca} comparison over such a period reflects the outage rather than the algorithm, we exclude every period whose average capacity falls below $5$~Mb/s from the replayed traces.
Per-period utilization is defined as
\begin{equation}\label{eq:utilization}
    U_{\mathrm{alg}}(p) \;=\; \bar{T}_{\mathrm{alg}}(p)\left(\bar{C}_{\mathrm{Trace}}(p)\right)^{-1},
\end{equation}

\begin{figure}[t!]
    \centering
    \includegraphics{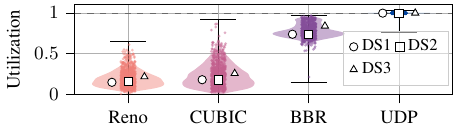}
    \vspace{-1em}
     \caption{Per-period utilization distribution across all 4381 paired periods. The markers indicate the medians for the three datasets.}
    \label{fig:utilization_cdf}
    \vspace{-1em}
\end{figure}

where $\bar{T}_{\mathrm{alg}}(p)$ is the mean throughput achieved by the algorithm over period $p$, measured at the receiver so that lost packets do not count towards utilization, and $\bar{C}_{\mathrm{Trace}}(p) = \frac{1}{|\mathcal{P}_p|}\sum_{t \in \mathcal{P}_p} C_p(t)$ is the mean reconstructed capacity of that period. Normalizing each period against its own capacity removes inter-period link variability and isolates \gls{cca} behavior.

\begin{figure}
    \centering
    \includegraphics{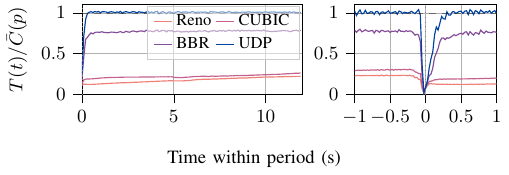}
    \vspace{-1em}
    \caption{\gls{fai}-aligned period-ensemble normalized utilization (across 4381 periods). The left-hand shows across the 15 seconds \gls{fai}, while the right-hand shows 1 second before and after \gls{ho}.}
    \label{fig:ho_response}
    
\end{figure}

\begin{figure}[t]
    \centering
    \includegraphics{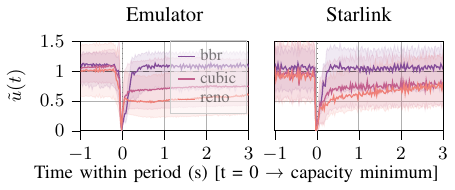}
    \vspace{-1em}
    \caption{\gls{fai} boundary behavior between emulator and Starlink.} %
    \label{fig:recovery_time_starlink}
    \vspace{-1em}
\end{figure}

\begin{figure*}[t!]
    \centering
    \includegraphics{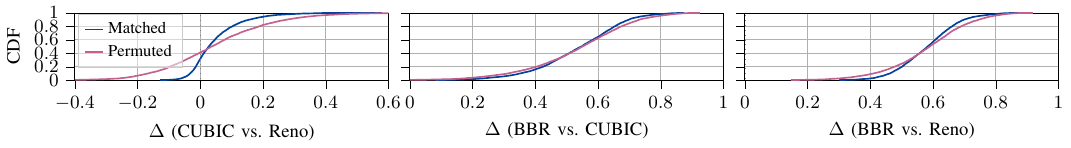}

    \vspace{-1em}
    \caption{Per-period utilization difference: paired over matched vs.\ permuted period indices emulating an unpaired design (1000 shuffles).}
    \vspace{-1em}
    \label{fig:paired_resolution}
\end{figure*}

Fig.~\ref{fig:utilization_cdf} shows the distribution of per-period utilization across all evaluated algorithms. Saturating \gls{udp} replayed through the emulator achieves an average per-period utilization of 0.998. This negligible error can be traced to minor inaccuracies in the production of $r_c$.
\gls{bbr} achieves an average per-period utilization of 0.77, much higher than that of CUBIC at 24 and Reno at 19.
This ordering and magnitude match live Starlink measurements from the literature~\cite{garcia2025tcp}, which report single-flow \gls{bbr} utilization at $\approx$0.73 of measured \gls{udp} throughput, recovered by averaging over 180 periods, whereas pairing resolves the difference within individual periods.

Aligning \gls{cca} behavior across 4381 periods yields a population-level response of each algorithm to the \gls{ho}, the disruption that dominates \gls{cca} behavior over Starlink. We normalize this response by $\bar{C}_{\mathrm{Trace}}(p)$, allowing individual bins to exceed 1 when instantaneous capacity is above the period mean. 
Fig.~\ref{fig:ho_response} shows the \gls{ho}-aligned ensemble in normalized utilization units. For \gls{bbr}, the post-\gls{ho} utilization ramps to its steady-state rate quickly, whereas CUBIC and Reno have a slow and near-constant rise, which is then reset upon the next \gls{ho}. This is consistent with the slower linear increase of these algorithms in congestion avoidance mode, while \gls{bbr} can ramp up exponentially through cycle gain probing: once every $8$ \glspl{rtt}, it increases its pace by $25\%$ to probe for additional capacity, then decreases it for an equivalent period. This allows it to grow by $25\%$ at every cycle, quickly reaching stability.

The right side of Fig.~\ref{fig:ho_response} shows a zoomed-in version centered on the \gls{ho}. Following the $\sim$30~ms full blackout, \gls{bbr} returns to a stable point after $\sim$300~ms and is the only algorithm that recovers in the strict sense, ramping to its plateau near $\approx0.7$ and holding it for the remainder of the period. CUBIC and Reno never plateau: their utilization rises more or less linearly across the entire period until it is cut off by the next \gls{ho}, consistently with their congestion avoidance phase following recovery. Neither reaches steady state within a period, so their effective utilization is set by the ramp rather than by any attained rate. In this case, a full reset to a slow start phase would probably yield a better outcome, as it would allow for a quicker ramp-up.

We then compare the per-algorithm stability through a per-algorithm normalization
\begin{equation}\label{eq:self_norm}
    \tilde{u}_{\mathrm{alg}}(t) = \frac{T_{\mathrm{alg}}(t)}{\bar{T}_{\mathrm{alg}}(p)},
    \qquad
    \bar{T}_{\mathrm{alg}}(p) = \frac{1}{|\mathcal{P}_p|}\sum_{t\in\mathcal{P}_p} T_{\mathrm{alg}}(p,t).
\end{equation}
This allows us to compare periods against each other as well as the emulation against Starlink with \gls{cca} running. For this, we generated 8-hour datasets of \gls{bbr}, CUBIC, and Reno, focusing not on the rate but on the per-period behavior. Comparing the recovery behavior in Fig. \ref{fig:recovery_time_starlink}, we normalize with Eq.~\eqref{eq:self_norm} to analyze the behavior of the \gls{cca} near the \gls{ho} boundary.
Both panels show the same ordering and recovery shape: following the capacity minimum at the \gls{fai}, \gls{bbr} recovers to its normalized steady state within $\sim$400 ms, while CUBIC and Reno rise slowly in the same order in both the emulator and live Starlink. Exceeding 100\% utilization before the boundary is permitted by the self-normalization in Eq.~\eqref{eq:self_norm}.
The live traces are visibly noisier. This is, however, expected: the two panels are not the same channel realization. Live Starlink and the traces for the emulation were captured on different days, and drift in link statistics may cause further issues: a datatrace created 3 months later than the others was found to have 30\% less capacity than the other 2.
Beyond this, two modeling choices affect the loss-based algorithms: the injected loss profile is real but uncorrelated with the specific capacity and \gls{rtt} realization against which it is replayed, since joint measurement of loss, capacity, and \gls{rtt} is precluded; and DropTail conservatively replaces Starlink's \texttt{fq\_codel} \gls{aqm}. The agreement in the recovery performance despite these differences indicates that the emulator reproduces the mechanism of each \gls{cca}'s \gls{fai} response.

With replicable trace definitions we can quantify a per-period paired difference of two \gls{cca} algorithms as
\begin{equation}
    \Delta(p) = U(p,\mathrm{alg}_1) - U(p,\mathrm{alg}_2),
\end{equation}
using matched periods, while randomly permuting the period indices between the algorithms reproduces what an unpaired design in practice observes, each algorithm on different channel realizations. Fig.~\ref{fig:paired_resolution} contrasts the two across the algorithms, and shows an insight between CUBIC and Reno. Through pairing, we observe that CUBIC outperforms Reno in 70\% of individual periods, whereas the unpaired distribution straddles zero, reaching $-3\%$ at its lower quartile, and cannot attribute an observed difference to the \gls{cca} rather than to the periods it happened to sample, though it can conclude that CUBIC would have an overall better utilization. In general, the CDFs for shuffled periods do not match very well even in cases with the same mean, leading to potential mistakes in interpreting the results that are avoided by the paired approach.

\begin{figure}
    \centering
    \includegraphics{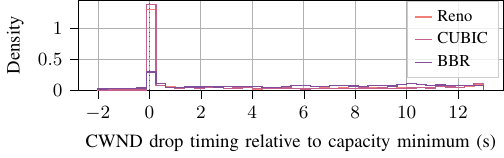}
    \vspace{-1em}
    \caption{Attribution of per-period largest \gls{cwnd} decreases for CUBIC and Reno: timing relative to the \gls{ho} boundary (left) and bottleneck queue occupancy preceding the decrease.}
    \label{fig:cc_internals}
\end{figure}

\begin{figure}[t!]
    \centering
    \includegraphics{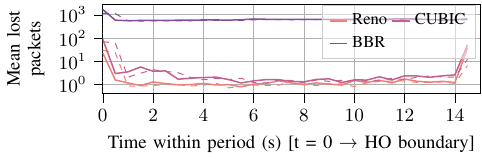}
        \vspace{-1em}
    \caption{Retransmissions (solid) and \texttt{qdisc} drops (dashed) over 500~ms windows.}
    \label{fig:retransmissions}
    \vspace{-1em}
\end{figure}

The emulation environment allows us to clearly see not only that the loss-based algorithms reset, but why. Fig.~\ref{fig:cc_internals} attributes each period's largest multiplicative decrease to its trigger by pairing its timing relative to the \gls{ho} boundary. For CUBIC and Reno, the largest per-period decreases are due to false congestion, associated with the \gls{ho}. We can further observe this behavior in Fig. \ref{fig:retransmissions}, which shows the occurrence and location of retransmissions and packet loss with a log-normalized y-axis. While there is a near-constant packet loss along the period, tied to the injected random packet loss profile, the major source of loss occurs at the \gls{ho}. This is particularly visible for CUBIC and Reno. For \gls{bbr} there always has a steady stream of packet loss and retransmissions due to its probing mechanism, filling out system buffers rapidly, though \gls{bbr} also experienced an increased loss close to the \gls{ho}. This behavior is also due to the drivers behind \gls{bbr}'s design: the algorithm was designed for heavy traffic under bufferbloat~\cite{gettys2012bufferbloat}, and Starlink's limited bottleneck buffers generate known issues in \gls{bbr}v1~\cite{drucker2024bbr}.
The \gls{ho} is thus the primary event shaping \gls{cca} behavior; the steady-state deficit of Fig.~\ref{fig:ho_response} is set by the algorithms' intra-period dynamics, especially, not by failures to track the channel itself.

Under the DropTail queue, queueing-induced \gls{rtt} inflation is bounded by the conservatively sized drain time ($\leq$ $\sim$9~ms, consistent with the $\sim$ 8~ms loaded--unloaded gap observed live under Starlink's \gls{aqm}), and its per-algorithm distribution would reflect the queue model rather than the algorithms, since loss-based senders fill a DropTail buffer by design while live \texttt{fq\_codel} keeps standing queues short; \gls{aqm}-configured emulation is future work to more accurately represent the queuing systems.
\gls{bbr}'s higher utilization comes at a measurable cost: it sustains more than $1000$ retransmissions per second, while the loss-based algorithms incur close to none. Future analyses with more recent extensions of \gls{bbr}, which are designed to alleviate the excessive retransmission issue, will resolve the question, but these versions do not currently have a kernel implementation.

\section{Conclusion}
\label{sec:conclusion}

This work addressed the paired measurement problem for \glspl{cca} over Starlink: as the capacity and \gls{rtt} cannot be measured simultaneously, fair comparisons between algorithms are difficult. After a measurement campaign over Starlink, we showed that capacity and \gls{rtt} are semi-stationary across the same $15$~s \gls{fai}, and used block bootstrapping to reconstruct joint traces from alternating measurements over non-overlapping windows. The resulting synthetic traces reproduce the marginal temporal structure of real measurements, and can be replayed at will. We then designed an emulator and tested the performance of \gls{tcp} \gls{bbr}, CUBIC, and Reno, reproducing the ordering and the magnitude reported from live Starlink traces and analyzing the causes of performance issues.

By defining a fair evaluation procedure that can be easily extended with new measurements and is faithful to real conditions while allowing for replicability and statistical pairedness, this work represents an important step towards the development of Starlink-specific solutions at the transport layer. In future work, we will exploit the framework to test and characterize modifications to existing \glspl{cca} that go beyond the simple interventions existing in the literature.

\section*{Use of AI Disclosure}
Claude Code assisted the authors in implementing analysis and plotting code and configuring logging and data processing. The authors reviewed and validated all generated outputs, cross-checking results against references and raw measurements and verifying the correct application of evaluation metrics. The manuscript was written in full by the authors, with Claude used subsequently to suggest improvements to grammar and clarity. All such suggestions were reviewed and edited by the authors, who take full responsibility for the submitted text.

\glsresetall

\section*{Acknowledgment}
This work was supported, in part, by the Velux Foundation,
Denmark, through the Villum Investigator Grant WATER, nr.
37793 and in part by the SNS JU MULTIPLY-6G project (Grant Agreement No.~101293106).

\bibliographystyle{IEEEtran}
\bibliography{references}

% Generated by IEEEtran.bst, version: 1.14 (2015/08/26)
\begin{thebibliography}{10}
\providecommand{\url}[1]{#1}
\csname url@samestyle\endcsname
\providecommand{\newblock}{\relax}
\providecommand{\bibinfo}[2]{#2}
\providecommand{\BIBentrySTDinterwordspacing}{\spaceskip=0pt\relax}
\providecommand{\BIBentryALTinterwordstretchfactor}{4}
\providecommand{\BIBentryALTinterwordspacing}{\spaceskip=\fontdimen2\font plus
\BIBentryALTinterwordstretchfactor\fontdimen3\font minus \fontdimen4\font\relax}
\providecommand{\BIBforeignlanguage}[2]{{%
\expandafter\ifx\csname l@#1\endcsname\relax
\typeout{** WARNING: IEEEtran.bst: No hyphenation pattern has been}%
\typeout{** loaded for the language `#1'. Using the pattern for}%
\typeout{** the default language instead.}%
\else
\language=\csname l@#1\endcsname
\fi
#2}}
\providecommand{\BIBdecl}{\relax}
\BIBdecl

\bibitem{lopez2023connecting}
M.~López, S.~B. Damsgaard, I.~Rodríguez, and P.~Mogensen, ``Connecting rural areas: An empirical assessment of {5G} terrestrial-{LEO} satellite multi-connectivity,'' in \emph{97th Vehicular Technology Conference (VTC2023-Spring)}.\hskip 1em plus 0.5em minus 0.4em\relax IEEE, 2023.

\bibitem{lopez202212}
------, ``An empirical analysis of multi-connectivity between {5G} terrestrial and {LEO} satellite networks,'' in \emph{Global Communications Conference Workshops (GLOBECOM Wkshps)}.\hskip 1em plus 0.5em minus 0.4em\relax IEEE, 2022.

\bibitem{khorov2023boosting}
E.~Khorov, A.~Krasilov, M.~Susloparov, and L.~Kong, ``Boosting {TCP} \& {QUIC} performance in {mmWave}, terahertz, and lightwave wireless networks: A survey,'' \emph{IEEE Communications Surveys \& Tutorials}, vol.~25, no.~4, pp. 2862--2891, 2023.

\bibitem{garcia2024fine}
J.~Garcia, M.~Beckerle, S.~Sundberg, and A.~Brunstrom, ``Modeling and predicting {Starlink} throughput with fine-grained burst characterization,'' \emph{Computer Communications}, vol. 234, p. 108090, 2025.

\bibitem{pan2024measuring}
J.~Pan, J.~Zhao, and L.~Cai, ``Measuring the satellite links of a {LEO} network,'' in \emph{International Conference on Communications (ICC)}.\hskip 1em plus 0.5em minus 0.4em\relax IEEE, 2024, pp. 4439--4444.

\bibitem{casparsen2026statistical}
A.~Casparsen, J.~E. Jakobsen, J.~J. Nielsen, P.~Popovski, and I.~Leyva-Mayorga, ``Statistical characterization and prediction of {E2E} latency over {LEO} satellite networks,'' \emph{Wireless Technology}, vol.~2, p.~36, 2026.

\bibitem{qin2025timing}
W.~Qin, A.~M. Graff, Z.~L. Clements, Z.~M. Komodromos, and T.~E. Humphreys, ``Timing properties of the {S}tarlink {K}u-{B}and downlink,'' \emph{IEEE Transactions on Aerospace and Electronic Systems}, vol.~62, pp. 727--744, 2026.

\bibitem{garcia2023multi}
J.~Garcia, S.~Sundberg, G.~Caso, and A.~Brunstrom, ``Multi-timescale evaluation of {S}tarlink throughput,'' in \emph{1st Workshop on LEO Networking and Communication (LEO-NET)}.\hskip 1em plus 0.5em minus 0.4em\relax ACM, 2023, pp. 31--36.

\bibitem{cardwell2016bbr}
N.~Cardwell, Y.~Cheng, C.~S. Gunn, S.~H. Yeganeh, and V.~Jacobson, ``{BBR}: congestion-based congestion control,'' \emph{Communications of the ACM}, vol.~60, no.~2, p. 58–66, 2017.

\bibitem{ma2023network}
S.~Ma, Y.~C. Chou, H.~Zhao, L.~Chen, X.~Ma, and J.~Liu, ``Network characteristics of {LEO} satellite constellations: A {S}tarlink-based measurement from end users,'' in \emph{Conference on Computer Communications (INFOCOM)}.\hskip 1em plus 0.5em minus 0.4em\relax IEEE, 2023.

\bibitem{cao2023satcp}
X.~Cao and X.~Zhang, ``{SaTCP}: Link-layer informed {TCP} adaptation for highly dynamic {LEO} satellite networks,'' in \emph{Conference on Computer Communications (INFOCOM)}.\hskip 1em plus 0.5em minus 0.4em\relax IEEE, 2023.

\bibitem{kamel2024starquic}
V.~Kamel, J.~Zhao, D.~Li, and J.~Pan, ``{StarQUIC}: Tuning congestion control algorithms for {QUIC} over {LEO} satellite networks,'' in \emph{2nd International Workshop on LEO Networking and Communication (LEO-NET)}, 2024, p. 43–48.

\bibitem{zhao2025satpipe}
D.~Zhao, X.~Zhang, and M.~Lee, ``{SatPipe}: Deterministic {TCP} adaptation for highly dynamic {LEO} satellite networks,'' in \emph{Conference on Computer Communications (INFOCOM)}.\hskip 1em plus 0.5em minus 0.4em\relax IEEE, 2025.

\bibitem{mazilu2025evaluating}
M.~Mazilu, A.~Valentine, I.~Wakeman, and G.~Parisis, ``An experimental study of congestion control in {LEO} satellite networks,'' in \emph{IFIP Networking Conference}.\hskip 1em plus 0.5em minus 0.4em\relax IEEE, 2026.

\bibitem{barbosa2023comparative}
G.~Barbosa, S.~Theeranantachai, B.~Zhang, and L.~Zhang, ``A comparative evaluation of {TCP} congestion control schemes over {Low}-{Earth}-{Orbit} ({LEO}) satellite networks,'' in \emph{18th Asian Internet Engineering Conference (AINTEC)}.\hskip 1em plus 0.5em minus 0.4em\relax ACM, 2023, p. 105–112.

\bibitem{ohmori2025leo}
M.~Ohmori, K.~Ogawa, H.~Kashiwazaki, and T.~Ikenaga, ``{LEO} satellite-friendly {TCP} congestion control,'' in \emph{20th Asian Internet Engineering Conference (AINTEC)}.\hskip 1em plus 0.5em minus 0.4em\relax ACM, 2025, p. 87–92.

\bibitem{garcia2025tcp}
J.~Garcia, S.~Sundberg, and A.~Brunstrom, ``{TCP} congestion control performance over {S}tarlink,'' in \emph{Applied Networking Research Workshop (ANRW)}.\hskip 1em plus 0.5em minus 0.4em\relax ACM, 2025, p. 70–77.

\bibitem{mohan2024multifaceted}
N.~Mohan, A.~E. Ferguson, H.~Cech, R.~Bose, P.~R. Renatin, M.~K. Marina, and J.~Ott, ``A multifaceted look at {S}tarlink performance,'' in \emph{Proceedings of the ACM Web Conference 2024}, 2024.

\bibitem{sentosa2025cellreplay}
W.~Sentosa, B.~Chandrasekaran, P.~B. Godfrey, and H.~Hassanieh, ``{CellReplay}: Towards accurate record-and-replay for cellular networks,'' in \emph{22nd Symposium on Networked Systems Design and Implementation (NSDI)}.\hskip 1em plus 0.5em minus 0.4em\relax USENIX, 2025, pp. 1169--1186.

\bibitem{tanveer2023making}
H.~B. Tanveer, M.~Puchol, R.~Singh, A.~Bianchi, and R.~Nithyanand, ``Making sense of constellations: Methodologies for understanding {S}tarlink's scheduling algorithms,'' in \emph{19th International Conference on Emerging Networking EXperiments and Technologies (CoNEXT)}.\hskip 1em plus 0.5em minus 0.4em\relax ACM, 2023, p. 37–43.

\bibitem{kleinrock1978principles}
L.~Kleinrock, ``Principles and lessons in packet communications,'' \emph{Proceedings of the IEEE}, vol.~66, no.~11, pp. 1320--1329, 1978.

\bibitem{politis1994large}
D.~N. Politis and J.~P. Romano, ``Large sample confidence regions based on subsamples under minimal assumptions,'' \emph{The Annals of Statistics}, vol.~22, no.~4, pp. 2031--2050, 1994.

\bibitem{politis2004automatic}
D.~N. Politis and H.~White, ``Automatic block-length selection for the dependent bootstrap,'' \emph{Econometric Reviews}, vol.~23, no.~1, pp. 53--70, 2004.

\bibitem{dulas2022method}
D.~Dulas, K.~Maraj-Zygmat, and K.~Walkowiak, ``Method of {5G} {TDD} midhaul multiplexing gain estimation based on system-level traffic measurements,'' in \emph{International Conference on Software, Telecommunications and Computer Networks (SoftCOM)}.\hskip 1em plus 0.5em minus 0.4em\relax IEEE, 2022.

\bibitem{spacex2024latency}
\BIBentryALTinterwordspacing
SpaceX. (2024) Improving {Starlink}'s latency. Accessed on July 31st, 2026. [Online]. Available: \url{https://www.starlink.com/public-files/StarlinkLatency.pdf}
\BIBentrySTDinterwordspacing

\bibitem{kolmogorov1933sulla}
A.~Kolmogorov, ``Sulla determinazione empirica di una legge di distribuzione [{On} empirical determination of a distribution law],'' \emph{Giornale dell’Istituto Italiano degli Attuari}, vol.~4, pp. 83--91, 1933.

\bibitem{vaserstein1969markov}
L.~N. Vaserstein, ``\foreignlanguage{russian}{ Марковские процессы на счетном произведении пространств, описывающие большие системы автоматов} [{Markov} processes over denumerable products of spaces, describing large systems of automata],'' \emph{Problemy Peredachi Informatsii}, vol.~5, no.~3, pp. 64--72, 1969.

\bibitem{lin2020doppelganger}
Z.~Lin, A.~Jain, C.~Wang, G.~Fanti, and V.~Sekar, ``Using {GANs} for sharing networked time series data: Challenges, initial promise, and open questions,'' in \emph{Internet Measurement Conference (IMC)}.\hskip 1em plus 0.5em minus 0.4em\relax ACM, 2020, p. 464–483.

\bibitem{caiado2006periodogram}
J.~Caiado, N.~Crato, and D.~Peña, ``A periodogram-based metric for time series classification,'' \emph{Computational Statistics \& Data Analysis}, vol.~50, no.~10, pp. 2668--2684, 2006.

\bibitem{welch1967use}
P.~Welch, ``The use of fast {F}ourier transform for the estimation of power spectra: {A} method based on time averaging over short, modified periodograms,'' \emph{IEEE Transactions on Audio and Electroacoustics}, vol.~15, no.~2, pp. 70--73, 1967.

\bibitem{ottens2025theaterq}
M.~Ottens, K.-S. Hielscher, and R.~German, ``{TheaterQ}: A {Qdisc} for emulation of dynamic satellite networks,'' in \emph{12th International Conference on Network Softwarization (NetSoft)}.\hskip 1em plus 0.5em minus 0.4em\relax IEEE, 2026, pp. 549--555.

\bibitem{gettys2012bufferbloat}
J.~Gettys and K.~Nichols, ``Bufferbloat: dark buffers in the {I}nternet,'' \emph{Communications of the ACM}, vol.~55, no.~1, p. 57–65, 2012.

\bibitem{kassem2022starlink}
M.~M. Kassem, A.~Raman, D.~Perino, and N.~Sastry, ``A browser-side view of {Starlink} connectivity,'' in \emph{22nd Internet Measurement Conference (IMC)}.\hskip 1em plus 0.5em minus 0.4em\relax ACM, 2022, p. 151–158.

\bibitem{drucker2024bbr}
R.~Drucker, G.~Baraskar, A.~Balasubramanian, and A.~Gandhi, ``{BBR} vs. {BBRv2}: A performance evaluation,'' in \emph{16th International Conference on COMmunication Systems \& NETworkS (COMSNETS)}.\hskip 1em plus 0.5em minus 0.4em\relax IEEE, 2024, pp. 379--387.

\end{thebibliography}

\end{document}